\documentclass[%
 aip,
 amsmath,amssymb,
 reprint,%
]{revtex4-1}

\usepackage{graphicx}
\usepackage{dcolumn}
\usepackage{bm}

\usepackage[utf8]{inputenc}
\usepackage[T1]{fontenc}
\usepackage{mathptmx}
\usepackage{etoolbox}

\makeatletter
\def\@email#1#2{%
 \endgroup
 \patchcmd{\titleblock@produce}
  {\frontmatter@RRAPformat}
  {\frontmatter@RRAPformat{\produce@RRAP{*#1\href{mailto:#2}{#2}}}\frontmatter@RRAPformat}
  {}{}
}%
\makeatother
\begin{document}

\title{TSDIA-based non-equilibrium turbulence modeling for porous-media representations of fractal trees}
\author{T. Tokiwa}
 \email{tokiwa.t.3c84@m.isct.ac.jp}%
\affiliation{
Faculty of Engineering, Institute of Science Tokyo, Tokyo, 152-8550, Japan.
}%

\author{R. Onishi}
 \email{onishi.ryo@scrc.iir.isct.ac.jp}
\affiliation{%
Supercomputing Research Center, Institute of Integrated Research, Institute of Science Tokyo, Tokyo, 152-8550, Japan.
}%

\date{\today}

\begin{abstract}
Accurate urban micrometeorological simulations
require appropriate representations of the
aerodynamic effects of trees.
Resolving detailed tree geometries is
computationally prohibitive at urban scales.
Trees are therefore commonly represented
as porous media in Reynolds-averaged
Navier--Stokes (RANS) simulations.
Conventional turbulence closures in these
simulations are consistent with classical
equilibrium dissipation scaling.
However, recent quasi-direct numerical
simulations based on the lattice Boltzmann
method (LBM) have revealed non-equilibrium
dissipation scaling in fractal tree wakes.
In this study, we develop a non-equilibrium
extension of the standard $k$--$\varepsilon$
model based on the two-scale direct-interaction
approximation (TSDIA).
We introduce corrections to the closure
relations for the eddy viscosity and
inverse turbulence time scale.
These corrections involve Lagrangian
derivatives of turbulent kinetic energy
(TKE) and its dissipation rate.
We consider a fractal tree at a
tree-height-based Reynolds number
$Re_H=120{,}000$.
We compare the equilibrium-based and
non-equilibrium RANS models with the
LBM reference at four grid resolutions.
The non-equilibrium model substantially
improves the prediction of turbulence
intensity, dissipation rate, and
dissipation-to-TKE ratio.
These improvements are achieved at all
four grid resolutions without adjusting
the coefficients in the non-equilibrium
corrections.
The model also predicts an approximately
proportional relationship between the
modeled energy-containing length scale
and the Taylor microscale, in qualitative
agreement with the LBM findings.
The proposed model reproduces key
characteristics of non-equilibrium
turbulence in fractal tree wakes without
resolving the detailed branching geometry.
This capability could improve urban
micrometeorological simulations.
\end{abstract}

\maketitle

\section{Introduction}
\label{sec:introduction}

Continued urbanization and increasing heat-related
risks highlight the need for effective urban
environmental assessment and planning
\cite{IPCC2023,UNHabitat2024}.
Accurate urban micrometeorological simulations
support these efforts by providing assessments
of urban ventilation, thermal environments,
and pollutant dispersion
\cite{Toparlar2017,Tominaga2023}.
Trees modify airflow and turbulence
in urban environments
\cite{GromkeRuck2007,DelPonte2025}.
Their aerodynamic effects must therefore
be adequately represented in these simulations.
Explicitly resolving detailed branching
geometries is computationally expensive
\cite{Yin2025}.
Trees are therefore commonly represented
as porous media in Reynolds-averaged
Navier--Stokes (RANS) simulations.
These simulations often use two-equation
turbulence models, such as the standard
$k$--$\varepsilon$ model
\cite{Mochida2008,Oshio2021}.
Here, $k$ is the turbulent kinetic energy
(TKE) and $\varepsilon$ is its dissipation rate.
Tree effects are represented by a momentum
sink and additional source terms in the
transport equations for $k$ and $\varepsilon$
\cite{Sanz2003,Katul2004}.
Previous studies have investigated
the formulation of these source terms
\cite{SanzKatul2007,VianaParenteLopes2021}.
Their coefficients have been calibrated
against measured and numerical data
\cite{Mochida2008,SilvaLopes2013,Zeng2020}.
However, these simulations have shown limited
accuracy in predicting turbulence in
tree wakes \cite{Dellwik2019,QiIshihara2018}.
They generally retain conventional
closure relations for the eddy viscosity
and turbulence time scale
\cite{Mochida2008,Oshio2021}.
These relations are consistent with
classical equilibrium dissipation scaling
\cite{Vassilicos2015,Yokoi2023}.

Under classical equilibrium dissipation scaling,
the dimensionless dissipation coefficient
$C_\varepsilon=\varepsilon L/u'^3$
is approximately constant at sufficiently
high Reynolds numbers \cite{Vassilicos2015}.
Here, $L$ is a characteristic length scale
of the energy-containing eddies, typically
represented by an integral length scale.
The quantity $u'$ is the root-mean-square
velocity fluctuation.
However, departures from this scaling have
been observed in various turbulent flows
\cite{Vassilicos2015,Dairay2015,CafieroVassilicos2019}.
Among these flows, grid-generated turbulence
provides a representative example.
Previous studies have identified
non-equilibrium dissipation scaling of
$C_\varepsilon\propto Re_\lambda^{-1}$
in certain downstream decay regions
for given inlet conditions
\cite{SeoudVassilicos2007,GomesFernandes2012,
ValenteVassilicos2012,Nagata2017}.
Here, $Re_\lambda=u'\lambda/\nu$ is the
Taylor-microscale Reynolds number, where
$\lambda$ is the Taylor microscale
and $\nu$ is the kinematic viscosity.
An approximately constant ratio $L/\lambda$
has also been reported in these regions
\cite{SeoudVassilicos2007,ValenteVassilicos2011}.

Similar non-equilibrium dissipation scaling
has been observed in fractal tree wakes.
Yin \textit{et al.} \cite{Yin2025}
investigated turbulence generated by fractal
trees using quasi-direct numerical simulations
based on the lattice Boltzmann method (LBM).
Their simulations resolved the detailed
branching geometries of the trees at
various Reynolds numbers.
At high Reynolds numbers, they identified
$C_\varepsilon\propto Re_\lambda^{-1}$
and an approximately constant ratio
$L_u/\lambda$ in the downstream decay region.
Here, $L_u$ is the longitudinal integral
length scale.
These findings suggest that the equilibrium-based
turbulence closure may underlie the reported
limitations of porous-media simulations
of tree wakes.
This motivates the incorporation of
non-equilibrium effects into the closure.

One theoretical approach to addressing
this issue is the two-scale direct-interaction
approximation (TSDIA).
Using TSDIA, Yoshizawa \cite{Yoshizawa1984}
derived non-equilibrium corrections to the
eddy viscosity and energy-containing
length scale.
Both corrections involve Lagrangian
derivatives of turbulence quantities
along the mean flow.
The length-scale correction also provides
a basis for modifying the inverse turbulence
time scale.
A TSDIA-based non-equilibrium eddy-viscosity
model has been shown to improve the prediction
of turbulent kinetic energy in homogeneous
shear turbulence \cite{YoshizawaNisizima1993}.

In this study, we develop a non-equilibrium
extension of the standard $k$--$\varepsilon$
model for porous-media representations
of fractal trees.
We introduce TSDIA-based corrections
to the closure relations for the eddy
viscosity and inverse turbulence time scale.
We compare the equilibrium-based and
non-equilibrium RANS models with LBM
reference data obtained under the conditions
reported by Yin \textit{et al.} \cite{Yin2025}.
The comparison covers four grid resolutions
and focuses on wake turbulence characteristics.

\section{Governing equations of the equilibrium-based model}
\label{sec:governing_equations}

We solve the steady, incompressible, isothermal
RANS equations with the $k$--$\varepsilon$ model
and a porous-media representation of a fractal tree.
The equilibrium-based (Eq) model uses
the conventional turbulence closure.
It serves as the baseline for the
non-equilibrium (NE) model.
The continuity equation and the transport
equations for mean momentum, $k$, and
$\varepsilon$ are given by
\begin{equation}
    \frac{\partial U_i}{\partial x_i}=0,
    \label{eq:continuity}
\end{equation}
\begin{equation}
    U_j\frac{\partial U_i}{\partial x_j}
    =
    -\frac{1}{\rho}
    \frac{\partial p^*}{\partial x_i}
    +\frac{\partial}{\partial x_j}
    \left[
        (\nu+\nu_t)
        \left(
            \frac{\partial U_i}{\partial x_j}
            +\frac{\partial U_j}{\partial x_i}
        \right)
    \right]
    +S_{u,i},
    \label{eq:momentum}
\end{equation}
\begin{equation}
    U_j\frac{\partial k}{\partial x_j}
    =
    \frac{\partial}{\partial x_j}
    \left[
        \left(\nu+\frac{\nu_t}{\sigma_k}\right)
        \frac{\partial k}{\partial x_j}
    \right]
    +P_k-\varepsilon+S_k,
    \label{eq:k_equation}
\end{equation}
\begin{equation}
    U_j\frac{\partial\varepsilon}{\partial x_j}
    =
    \frac{\partial}{\partial x_j}
    \left[
        \left(\nu+\frac{\nu_t}{\sigma_\varepsilon}\right)
        \frac{\partial\varepsilon}{\partial x_j}
    \right]
    +q
    \left(
        C_{\varepsilon1}P_k
        -C_{\varepsilon2}\varepsilon
    \right)
    +S_\varepsilon.
    \label{eq:epsilon_equation}
\end{equation}
Here, $U_i$ denotes the $i$th component
of the mean velocity vector $\boldsymbol{U}$.
The modified mean pressure is given by
$p^*=p+2\rho k/3$, where $p$ is the mean
pressure and $\rho$ is the fluid density.
The quantities $\nu$, $\nu_t$, and $q$ denote
the kinematic viscosity, eddy viscosity, and
inverse turbulence time scale, respectively.
The shear-production term is given by
$P_k=\nu_t
(\partial U_i/\partial x_j
+\partial U_j/\partial x_i)
\partial U_i/\partial x_j$.
We use the standard $k$--$\varepsilon$ model
coefficients \cite{LaunderSpalding1974}:
$C_{\varepsilon1}=1.44$, $C_{\varepsilon2}=1.92$,
$\sigma_k=1.0$, and $\sigma_\varepsilon=1.3$.
The terms $S_{u,i}$, $S_k$, and $S_\varepsilon$
denote the tree-induced source terms in the
momentum, $k$, and $\varepsilon$ equations,
respectively.
In the Eq model, the conventional closure
relations for $\nu_t$ and $q$ are given by
\begin{align}
    \nu_t^{\mathrm{Eq}}
    &=C_\mu\frac{k^2}{\varepsilon},
    \label{eq:equilibrium_nut}\\
    q^{\mathrm{Eq}}
    &=\frac{\varepsilon}{k},
    \label{eq:equilibrium_timescale}
\end{align}
where $C_\mu=0.09$.

Here, we relate the conventional closure
relations for $\nu_t$ and $q$
to dissipation scaling.
We use $\sqrt{k}$ and $L$ as the characteristic
velocity and length scales of energy-containing
eddies.
Assuming $u'\propto\sqrt{k}$, the definition
of $C_\varepsilon$ gives
\begin{equation}
    L=C_\varepsilon\frac{u'^3}{\varepsilon}
    \propto C_\varepsilon
    \frac{k^{3/2}}{\varepsilon}.
    \label{eq:length_scaling}
\end{equation}
Following the Kolmogorov--Prandtl expression
\cite{Yokoi2023}, the eddy viscosity scales as
\begin{equation}
    \nu_t
    \propto\sqrt{k}L
    \propto C_\varepsilon
    \frac{k^2}{\varepsilon}.
    \label{eq:nut_scaling}
\end{equation}
The inverse turbulence time scale $q$
is proportional to the reciprocal
of the eddy turnover time:
\begin{equation}
    q
    \propto\frac{\sqrt{k}}{L}
    \propto\frac{1}{C_\varepsilon}
    \frac{\varepsilon}{k}.
    \label{eq:timescale_scaling}
\end{equation}
Under classical equilibrium dissipation scaling,
$C_\varepsilon$ is approximately constant
\cite{Vassilicos2015}.
The resulting scaling relations are
\begin{align}
    \nu_t&\propto\frac{k^2}{\varepsilon},\\
    q&\propto\frac{\varepsilon}{k}.
    \label{eq:equilibrium_scalings}
\end{align}
The conventional closure relations in
Eqs.~(\ref{eq:equilibrium_nut}) and
(\ref{eq:equilibrium_timescale}) are therefore
consistent with classical equilibrium
dissipation scaling.

The tree-induced source terms are based on
established canopy-turbulence formulations
\cite{Sanz2003,Katul2004}.
For $S_k$, we adapt the simplified
wake-production formulation used by
Oshio \textit{et al.} \cite{Oshio2021}.
The tree-induced source terms $S_{u,i}$
and $S_k$ are given by
\begin{equation}
    S_{u,i}
    =-\frac{1}{2}C_D\mathrm{PAD}_i
    |\boldsymbol{U}|U_i,
    \label{eq:tree_drag}
\end{equation}
\begin{equation}
    S_k
    =\frac{1}{2}\beta_p C_D
    \mathrm{PAD}_{\mathrm{ave}}
    |\boldsymbol{U}|^3,
    \label{eq:tree_k_source}
\end{equation}
where $C_D$ is the drag coefficient.
The wake-production coefficient $\beta_p$
controls the contribution of drag-induced
energy loss to TKE production.
The plant area density (PAD) is defined
as the projected area of tree elements
per unit cell volume.
Here, $\mathrm{PAD}_i$ denotes the PAD
in the $i$th direction.
The quantity $\mathrm{PAD}_{\mathrm{ave}}$
denotes its velocity-weighted average.
Following our previous study \cite{Tokiwa2026},
we adopt these PAD definitions.
The drag coefficient is evaluated cell-wise as
$C_D=C_D(n_{\mathrm{eff}},Re_{\mathrm{eff}})$.
The cell-effective branching order
$n_{\mathrm{eff}}$ characterizes the
unresolved branching geometry.
The cell-effective Reynolds number
$Re_{\mathrm{eff}}$ characterizes the
local flow conditions.

In conventional canopy-turbulence formulations,
the inverse turbulence time scale
$q^{\mathrm{Eq}}$ is also used to model
$S_\varepsilon$
\cite{Katul2004,VianaParenteLopes2021}.
Following this approach, we express
$S_\varepsilon$ in the Eq model as
\begin{equation}
    S_\varepsilon^{\mathrm{Eq}}
    =C_{\varepsilon4}q^{\mathrm{Eq}}S_k,
    \label{eq:equilibrium_epsilon_source}
\end{equation}
where $C_{\varepsilon4}$ is a model coefficient.
Various values of $C_{\varepsilon4}$ have been
used in previous studies
\cite{Katul2004,VianaParenteLopes2021}.
Rather than adjusting this coefficient
empirically, we introduce non-equilibrium
corrections to the turbulence closure.
We set $C_{\varepsilon4}=1$ to avoid
an additional empirical multiplier.
The same value is used in Eq and NE models
to isolate the effects of the
non-equilibrium corrections.

\section{TSDIA-based non-equilibrium turbulence closure}
\label{sec:tsdia}

TSDIA combines Kraichnan's direct-interaction
approximation (DIA) \cite{Kraichnan1959}
with a two-scale expansion
\cite{Yoshizawa1984}.
DIA is a statistical closure theory based
on two-time correlations and response functions.
The two-scale approach separates the slow
spatiotemporal variations of the mean field
from the fast variations of the fluctuating field.
The fluctuating field is expanded around
an isotropic basic field to account for
the effects of mean-field gradients and
slow variations of the turbulent field.

Using TSDIA, Yoshizawa \cite{Yoshizawa1984}
rederived the expressions for the eddy viscosity
and energy-containing length scale.
These expressions consist of equilibrium-based
leading-order terms and non-equilibrium
corrections.
Retaining first-order corrections, we obtain
the following expressions with dimensionless
correction parameters $\Lambda_\nu$
and $\Lambda_{\mathrm{s}}$:
\begin{align}
    \nu_t^{\mathrm{NE}}
    &\simeq
    \nu_t^{\mathrm{Eq}}(1-\Lambda_\nu),
    \label{eq:ne_nut_first_order}\\
    L^{\mathrm{NE}}
    &\simeq
    L^{\mathrm{Eq}}(1+\Lambda_{\mathrm{s}}).
    \label{eq:ne_length_scale_first_order}
\end{align}
For $\nu_t^{\mathrm{Eq}}$, we use the conventional
closure relation given by
Eq.~(\ref{eq:equilibrium_nut}).
For $L^{\mathrm{Eq}}$, we adopt Yoshizawa's
leading-order expression \cite{Yoshizawa1984}:
\begin{equation}
    L^{\mathrm{Eq}}
    =1.84\frac{k^{3/2}}{\varepsilon}.
    \label{eq:equilibrium_length_scale}
\end{equation}
The dimensionless correction parameters
$\Lambda_\nu$ and $\Lambda_{\mathrm{s}}$
involve Lagrangian derivatives of turbulence
quantities along the mean flow.
The Lagrangian derivative is defined as
\begin{equation}
    \frac{D}{Dt}
    =
    \frac{\partial}{\partial t}
    +U_j\frac{\partial}{\partial x_j}.
    \label{eq:lagrangian_derivative}
\end{equation}
For steady RANS simulations, this reduces to
$D/Dt=U_j\partial/\partial x_j$.
The resulting correction parameters are
\begin{align}
    \Lambda_\nu
    &=
    2.01\frac{1}{\varepsilon}\frac{Dk}{Dt}
    -
    1.34\frac{k}{\varepsilon^2}
    \frac{D\varepsilon}{Dt},
    \label{eq:lambda_nu}\\
    \Lambda_{\mathrm{s}}
    &=
    2.69\frac{1}{\varepsilon}\frac{Dk}{Dt}
    -
    1.58\frac{k}{\varepsilon^2}
    \frac{D\varepsilon}{Dt}.
    \label{eq:lambda_scale}
\end{align}
Yoshizawa \cite{Yoshizawa1984} evaluated
these numerical coefficients using
inertial-range approximations for
the two-time correlations and response
functions of the isotropic basic field.
We adopt these coefficients without
empirical adjustment.

From the scaling relation
$q\propto\sqrt{k}/L$ in
Eq.~(\ref{eq:timescale_scaling}),
the ratio of $q^{\mathrm{NE}}$ to $q^{\mathrm{Eq}}$
is given by
\begin{equation}
    \frac{q^{\mathrm{NE}}}{q^{\mathrm{Eq}}}
    \simeq
    \frac{L^{\mathrm{Eq}}}{L^{\mathrm{NE}}}
    \simeq
    \frac{1}{1+\Lambda_{\mathrm{s}}}.
    \label{eq:ne_timescale_first_order}
\end{equation}
For small $|\Lambda_{\mathrm{s}}|$,
this expression reduces to the first-order
approximation
$q^{\mathrm{NE}}\simeq
q^{\mathrm{Eq}}(1-\Lambda_{\mathrm{s}})$.

The eddy-viscosity correction factor
$1-\Lambda_\nu$ becomes non-positive
for $\Lambda_\nu\geq1$.
The inverse-time-scale correction factor
$(1+\Lambda_{\mathrm{s}})^{-1}$ becomes
singular at $\Lambda_{\mathrm{s}}=-1$
and negative for $\Lambda_{\mathrm{s}}<-1$.
To ensure positive correction factors,
we adopt a common correction function
based on the Pad\'e-type regularization
used by Yokoi \cite{Yokoi2023}:
\begin{equation}
    f(\Lambda)=
    \begin{cases}
        1-\Lambda, & \Lambda<0,\\[2pt]
        (1+\Lambda)^{-1}, & \Lambda\geq0.
    \end{cases}
    \label{eq:correction_function}
\end{equation}
This function is positive for all finite
$\Lambda$ and preserves the first-order
behavior $f(\Lambda)\simeq1-\Lambda$
for small $|\Lambda|$.
The resulting non-equilibrium closure
relations for $\nu_t$ and $q$ are
\begin{align}
    \nu_t^{\mathrm{NE}}
    &=
    \nu_t^{\mathrm{Eq}}f(\Lambda_\nu)
    =
    C_\mu\frac{k^2}{\varepsilon}
    f(\Lambda_\nu),
    \label{eq:ne_nut}\\
    q^{\mathrm{NE}}
    &=
    q^{\mathrm{Eq}}f(\Lambda_{\mathrm{s}})
    =
    \frac{\varepsilon}{k}
    f(\Lambda_{\mathrm{s}}).
    \label{eq:ne_timescale}
\end{align}
At given local values of $k$ and $\varepsilon$,
positive correction parameters reduce
the corresponding closure quantities.
Negative correction parameters increase them.
The corresponding characteristic length scale
is defined consistently with $q^{\mathrm{NE}}$ as
\begin{equation}
    L^{\mathrm{NE}}
    =
    \frac{L^{\mathrm{Eq}}}
    {f(\Lambda_{\mathrm{s}})}
    =
    1.84\frac{k^{3/2}}{\varepsilon}
    \frac{1}{f(\Lambda_{\mathrm{s}})}.
    \label{eq:ne_length_scale}
\end{equation}

The NE model uses $\nu_t^{\mathrm{NE}}$
and $q^{\mathrm{NE}}$ in the governing
equations given in
Sec.~\ref{sec:governing_equations}.
The tree-induced source term in the
$\varepsilon$ equation is therefore given by
\begin{equation}
    S_\varepsilon^{\mathrm{NE}}
    =C_{\varepsilon4}q^{\mathrm{NE}}S_k.
    \label{eq:ne_epsilon_source}
\end{equation}
The formulations of $S_{u,i}$ and $S_k$
and all model coefficients remain unchanged.
When the Lagrangian derivatives of $k$
and $\varepsilon$ vanish, the NE model
recovers the Eq closure relations.

\section{Computational setup}
\label{sec:setup}

\begin{figure*}[tb]
    \centering

    \begin{minipage}[b]{0.30\textwidth}
        \centering
        \includegraphics[width=\linewidth]
        {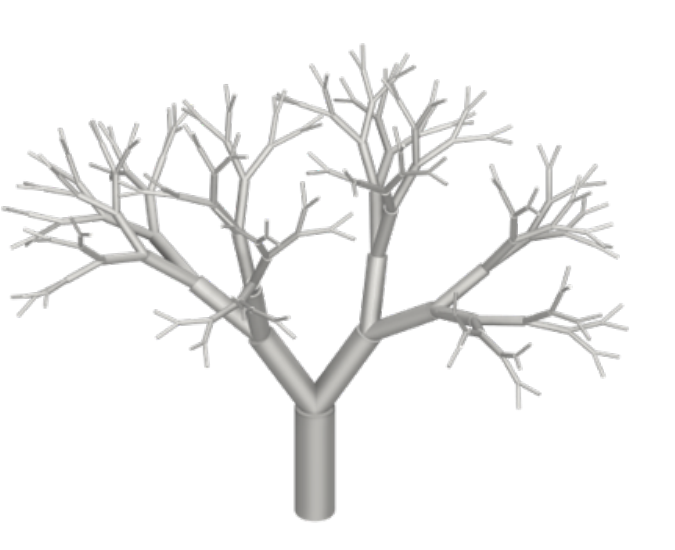}

        (a) Original tree
    \end{minipage}
    \hfill
    \begin{minipage}[b]{0.28\textwidth}
        \centering
        \includegraphics[width=\linewidth]
        {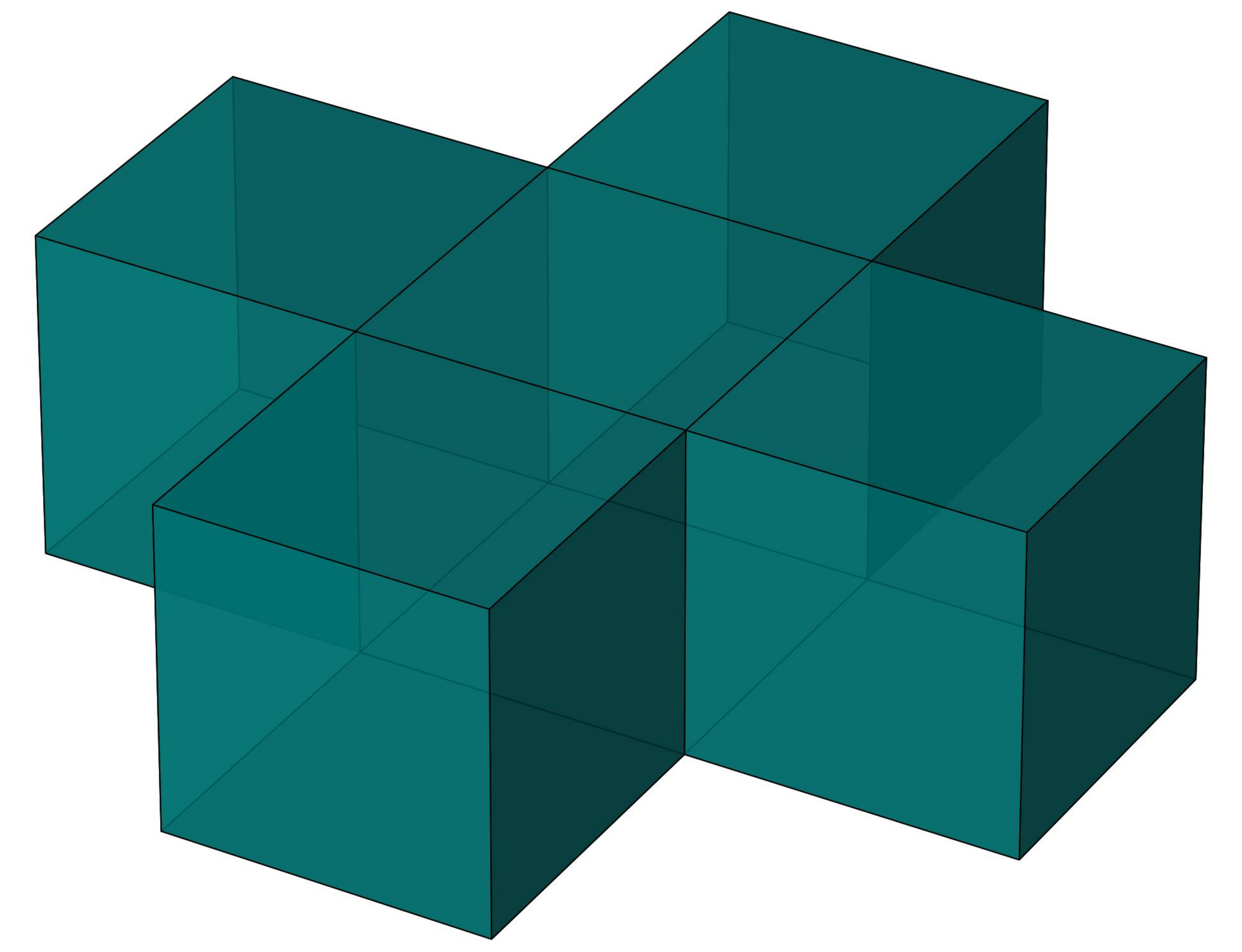}

        (b) $H/\Delta=1$
    \end{minipage}
    \hfill
    \begin{minipage}[b]{0.28\textwidth}
        \centering
        \includegraphics[width=\linewidth]
        {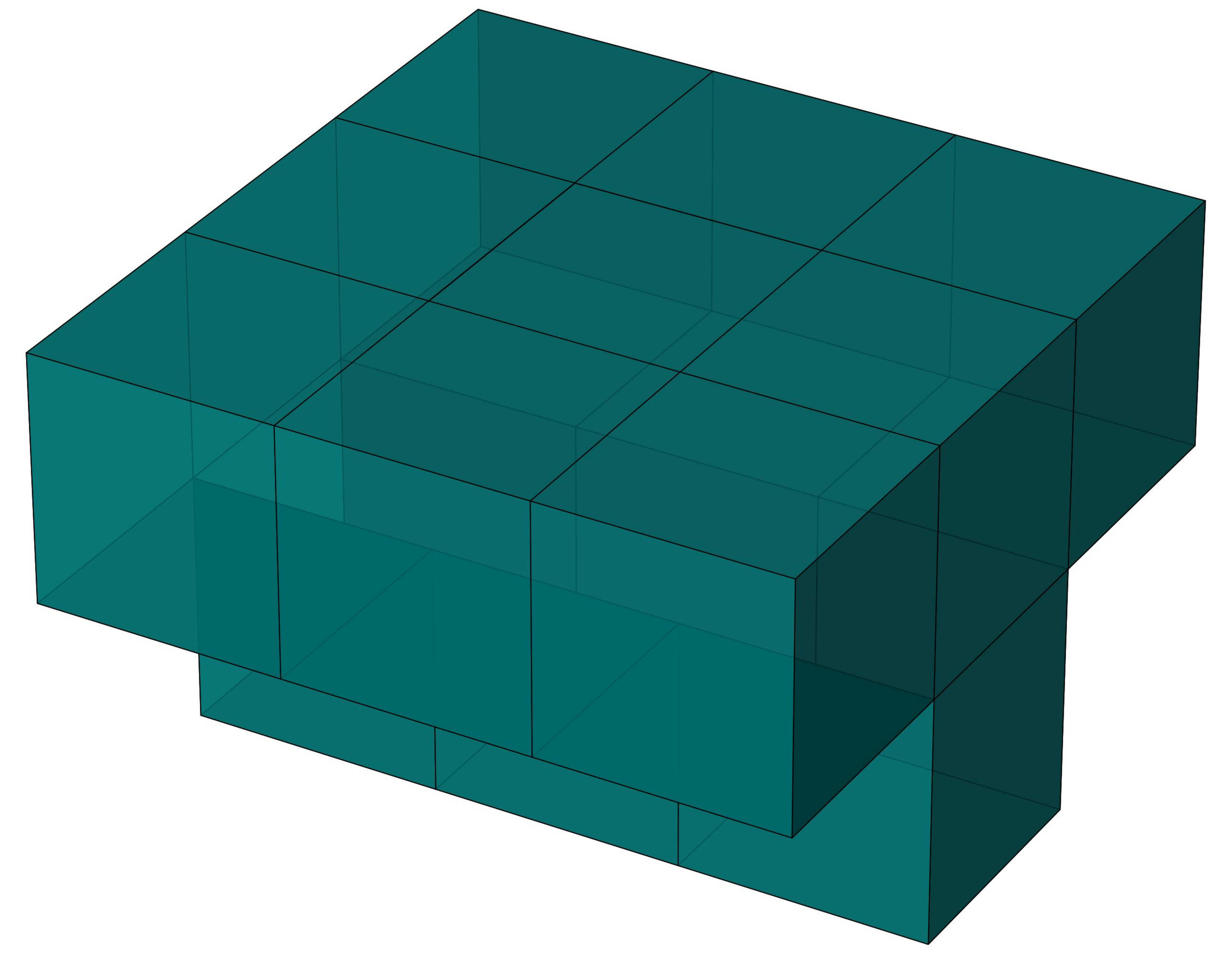}

        (c) $H/\Delta=2$
    \end{minipage}

    \par\vspace{1mm}

    \begin{minipage}[b]{0.26\textwidth}
        \centering
        \includegraphics[width=\linewidth]
        {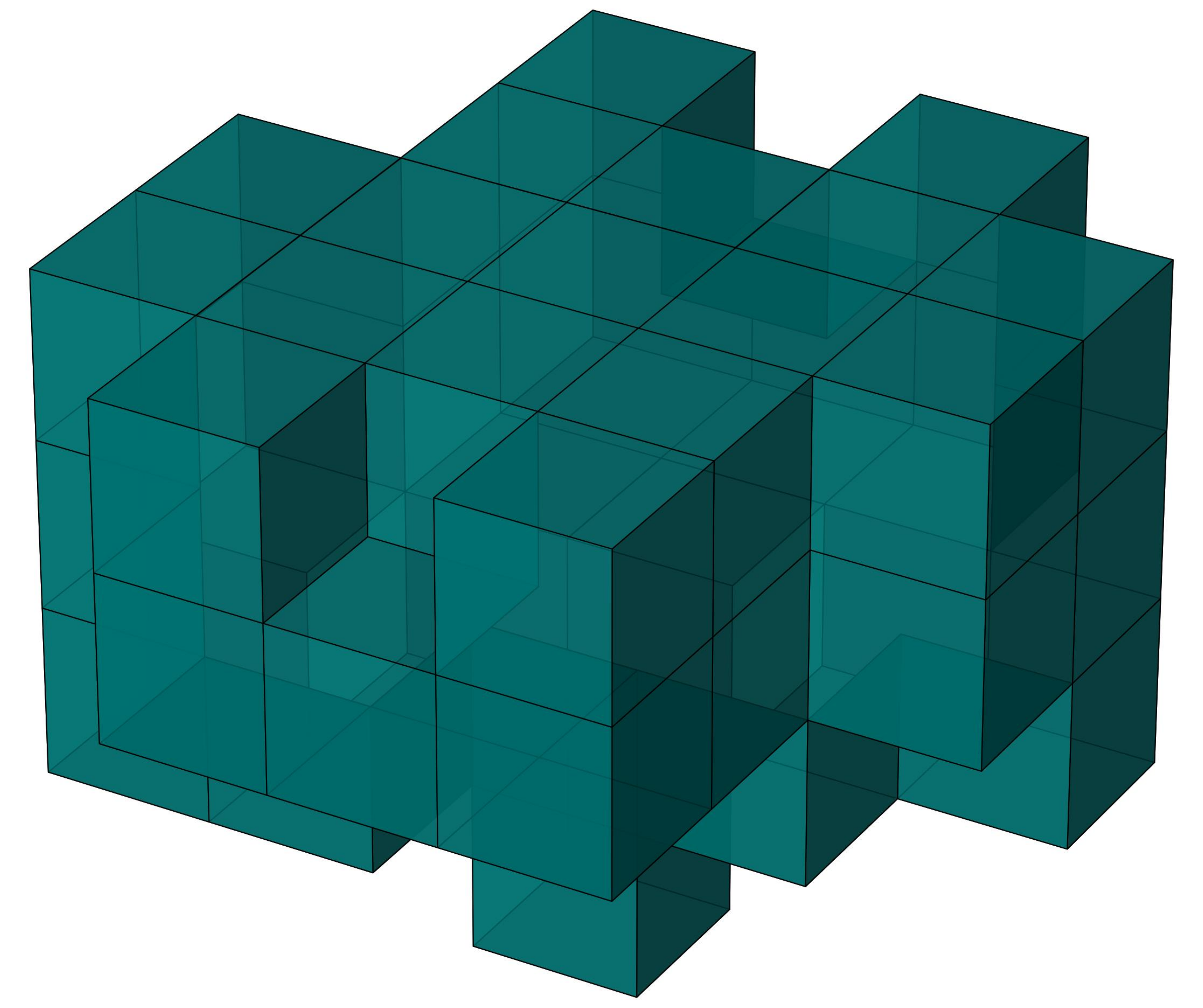}

        (d) $H/\Delta=4$
    \end{minipage}
    \hspace{0.04\textwidth}
    \begin{minipage}[b]{0.28\textwidth}
        \centering
        \includegraphics[width=\linewidth]
        {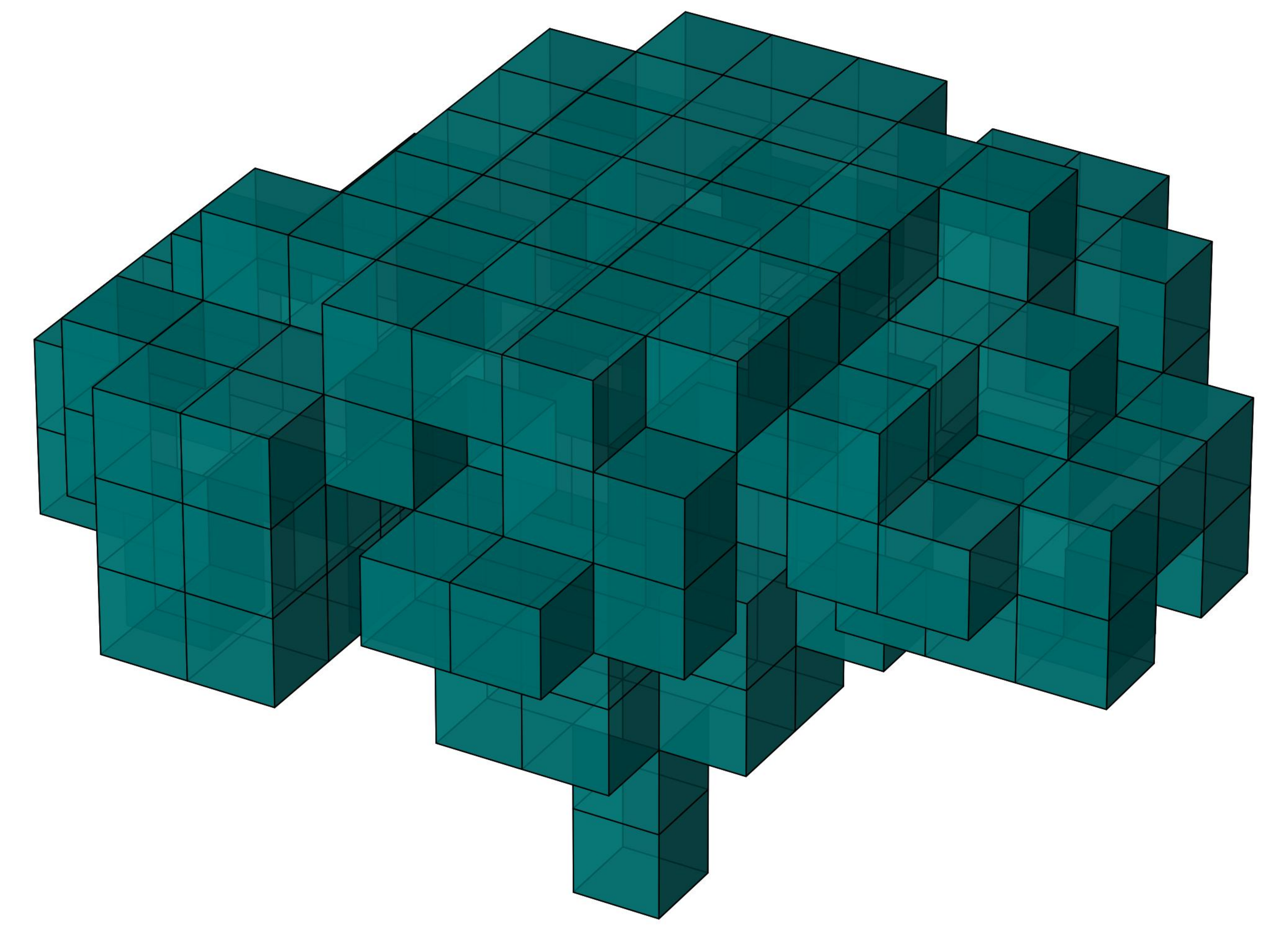}

        (e) $H/\Delta=8$
    \end{minipage}

    \caption{
    Fractal tree geometry and its
    porous-media representations.
    (a) Original fractal tree with
    branching order $n=8$.
    (b)--(e) Porous-media representations
    at four grid resolutions.
    Here, $H$ is the tree height and
    $\Delta$ is the grid spacing.
    }
    \label{fig:tree_repr}
\end{figure*}

We consider a fractal tree with branching
order $n=8$ used in our previous study
\cite{Tokiwa2026}.
The same tree geometry was used in the
LBM simulations of Yin \textit{et al.}
\cite{Yin2025}.
Figure~\ref{fig:tree_repr}(a) shows
the original tree geometry.
For the RANS simulations, the tree is
represented as porous media on
uniform Cartesian grids.
We consider four grid resolutions,
$H/\Delta=1,2,4,8$, where $H$ is
the tree height and $\Delta$ is
the grid spacing.
Figure~\ref{fig:tree_repr}(b)--(e)
show the corresponding porous-media
representations.

\begin{figure}[tb]
    \centering
    \includegraphics[width=\linewidth]
    {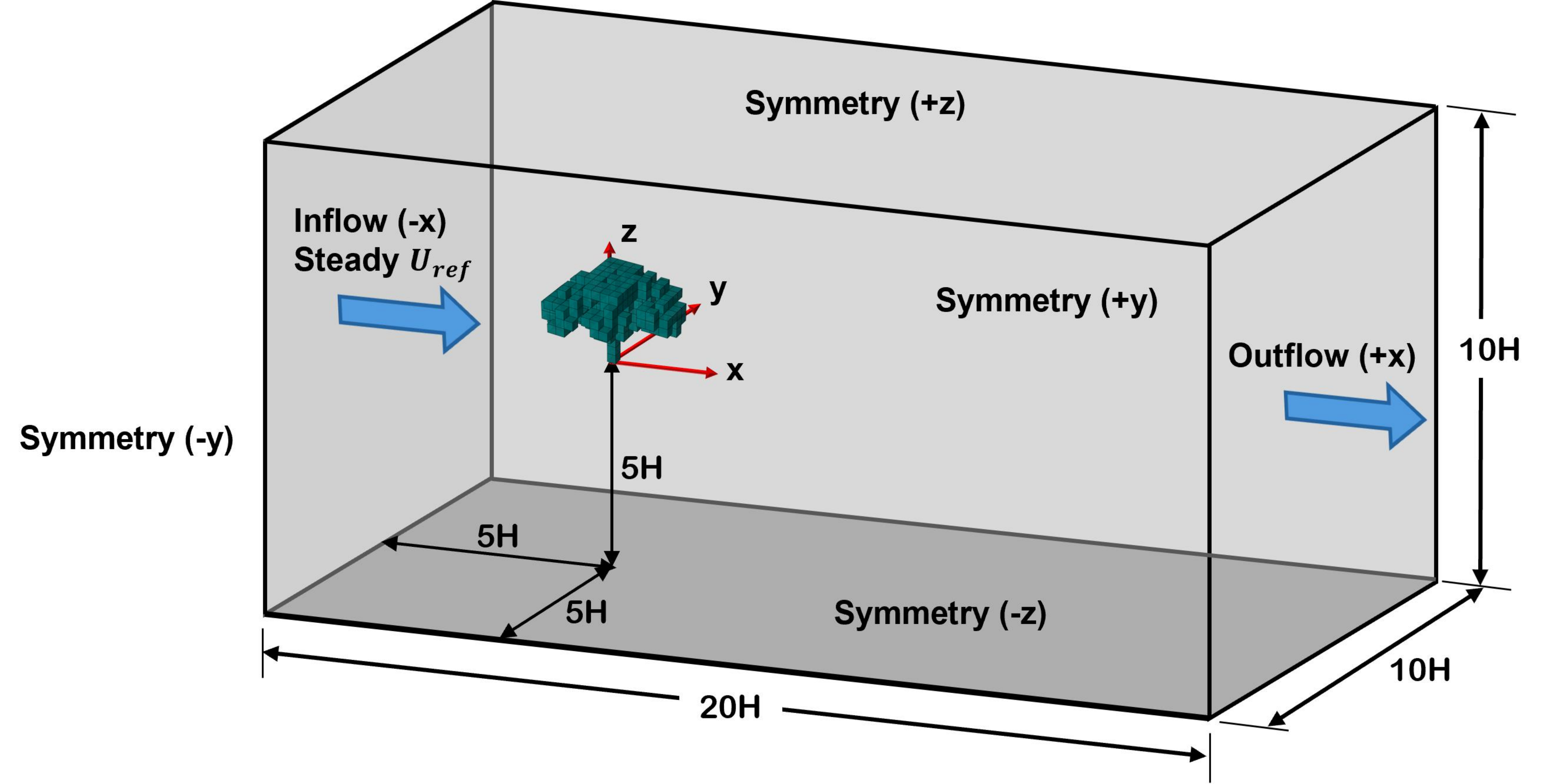}
    \caption{
    Computational domain and boundary
    conditions for the RANS simulations.
    }
    \label{fig:domain}
\end{figure}

Figure~\ref{fig:domain} shows the
computational domain and boundary conditions.
The domain dimensions are
$20H\times10H\times10H$
in the streamwise ($x$), lateral ($y$),
and vertical ($z$) directions, respectively.
The tree is located $5H$ downstream of
the inlet and centered in the lateral
and vertical directions.
The coordinate origin is located at
the center of the trunk base.
The domain dimensions were selected
to minimize boundary-confinement effects
following established CFD guidelines
\cite{Tominaga2008,Franke2007}.

The tree height is $H=1~\mathrm{m}$.
The kinematic viscosity is
$\nu=1.512\times10^{-5}~\mathrm{m^2/s}$.
We prescribe a uniform inlet velocity
of $U_{\mathrm{ref}}=1.8144~\mathrm{m/s}$.
The corresponding tree-height-based
Reynolds number is
$Re_H=U_{\mathrm{ref}}H/\nu=120{,}000$.
We select this Reynolds number because
Yin \textit{et al.} \cite{Yin2025}
observed non-equilibrium dissipation scaling
under these conditions.
To avoid singularities in the closure relations,
we prescribe small positive inlet values of
$k$ and $\varepsilon$ corresponding to
a turbulence intensity of $I_{\mathrm{in}}=10^{-5}$.
An outflow condition is imposed at the outlet.
The lateral, top, and bottom boundaries
are treated as symmetry boundaries,
following our previous study
\cite{Tokiwa2026}.

We solve the governing equations using
a modified version of \texttt{simpleFoam}
in OpenFOAM~11 \cite{openfoam_v11}.
The solver incorporates the non-equilibrium
corrections.
Pressure--velocity coupling is based on
the SIMPLEC algorithm.
The convective terms are discretized
using the \texttt{linearUpwind} scheme
for momentum and the bounded
\texttt{upwind} scheme for $k$ and
$\varepsilon$.
The diffusion terms are discretized
using central differencing.
For numerical stability, we evaluated
the Lagrangian derivatives in
Eqs.~\eqref{eq:lambda_nu} and
\eqref{eq:lambda_scale} using logarithmic
derivatives.
For $Q=k$ or $\varepsilon$, we used the
flux identity
\begin{equation}
    \boldsymbol{U}\cdot\nabla\ln Q
    =
    \nabla\cdot(\boldsymbol{U}\ln Q)
    -\ln Q\,\nabla\cdot\boldsymbol{U}.
\end{equation}
The logarithmic flux term was discretized
using the \texttt{Gauss upwind} scheme.
Under-relaxation factors of $0.2$
are applied to pressure, velocity,
$k$, and $\varepsilon$.
The iterations are terminated when the
normalized initial residuals fall below
$10^{-3}$ for pressure and $10^{-4}$
for all velocity components, $k$,
and $\varepsilon$.

The reference LBM data are obtained using
the same numerical method and computational
settings as those of Yin \textit{et al.}
\cite{Yin2025}.
As in the RANS simulations, a uniform
inflow at $Re_H=120{,}000$ is prescribed
in the LBM simulations.

We calibrated the wake-production coefficient
$\beta_p$ in Eq.~\eqref{eq:tree_k_source}
using the NE model.
The selected value of $\beta_p=0.12$
approximately reproduces the peak
plane-averaged turbulence intensity
of the LBM reference.
This value was retained for both models
at all four grid resolutions.
Appendix~\ref{app:betap} shows that adjusting
$\beta_p$ alone does not adequately reproduce
the turbulence intensity distribution in
the Eq model, even when the peak value
is closely matched.

\section{Results and discussion}
\label{sec:results}

\subsection{Streamwise evolution of turbulence intensity}
\label{sec:results_intensity}

\begin{figure}[htb]
    \centering
    \includegraphics[width=\linewidth]
    {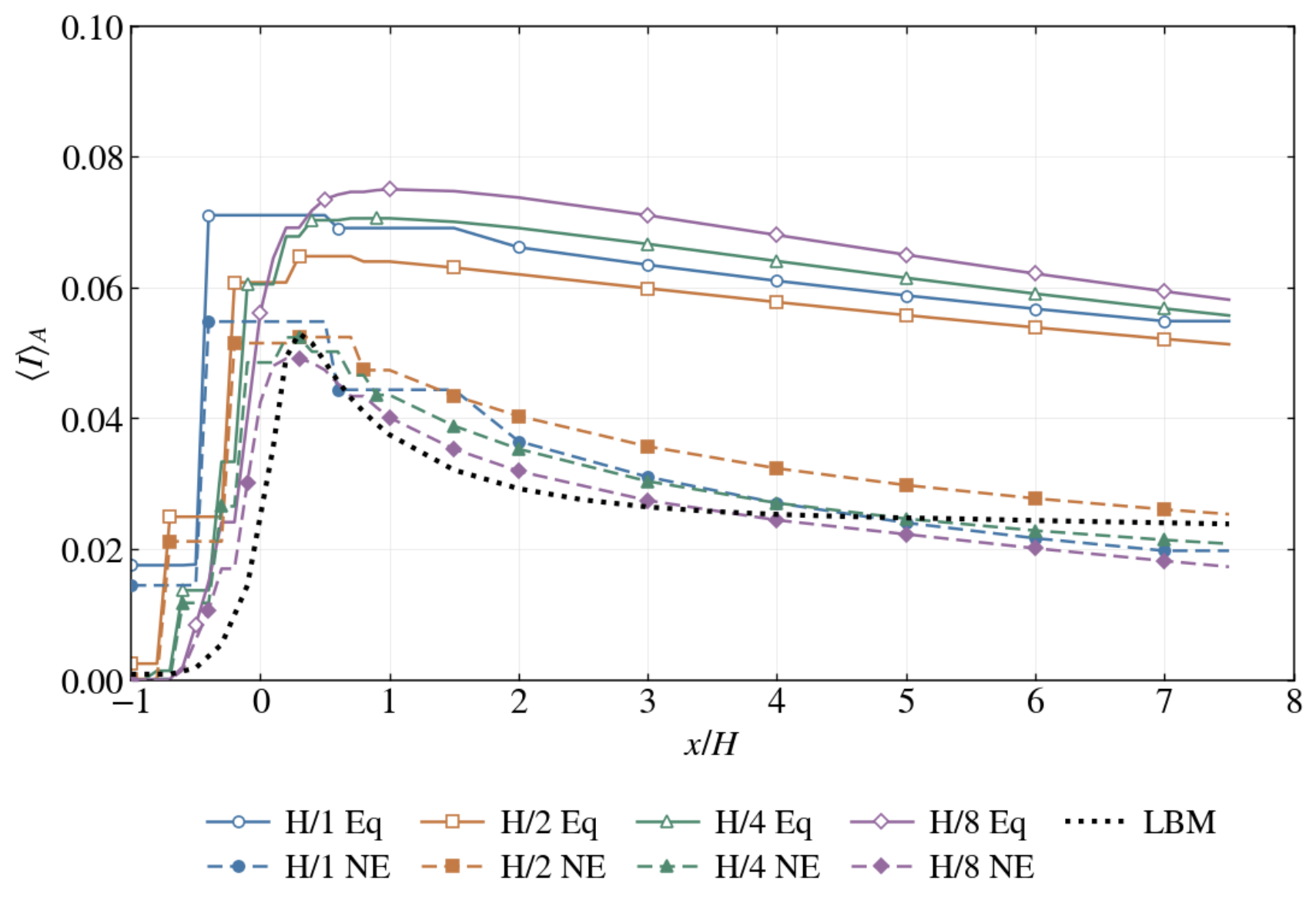}
    \caption{
    Streamwise distributions of plane-averaged
    turbulence intensity $\langle I\rangle_A$
    for the Eq and NE models at four grid
    resolutions ($\Delta=H/1,H/2,H/4,H/8$),
    compared with the LBM reference
    at $Re_H=120{,}000$.
    Solid lines with open symbols represent
    the Eq model, and dashed lines with
    filled symbols represent the NE model.
    Different symbol shapes indicate
    different grid resolutions.
    The black dotted line represents
    the LBM reference.
    The averaging region $A$ is the smallest
    rectangle in the $y$--$z$ plane enclosing
    the streamwise projection of the original
    tree geometry.
    }
    \label{fig:turbulence_intensity}
\end{figure}

Figure~\ref{fig:turbulence_intensity}
compares the streamwise distributions of
plane-averaged turbulence intensity
$\langle I\rangle_A$ predicted by the
Eq and NE models at the four grid
resolutions with the LBM reference.
We use plane-averaged values because
the transverse distributions are not
adequately resolved on coarser grids.
We adopt the definitions of turbulence
intensity and averaging region from
Yin \textit{et al.} \cite{Yin2025}.
The turbulence intensity is defined as
$I=\sqrt{2k/3}/U_{\mathrm{ref}}$.
The averaging region $A$ is the smallest
rectangle in the $y$--$z$ plane enclosing
the streamwise projection of the original
tree geometry.
The notation $\langle\cdot\rangle_A$
denotes the spatial average over $A$.

The Eq model substantially overestimates
the turbulence intensity in the downstream
wake at all four grid resolutions.
This overestimation is associated with
both higher peak values and slower
post-peak decay compared with the
LBM reference.
The NE model better reproduces the
streamwise distribution of turbulence
intensity.
In particular, the agreement with the
LBM reference in the post-peak decay
is improved at all four grid resolutions.

We fit the post-peak turbulence intensity
profiles to a power law:
\begin{equation}
    \langle I\rangle_A
    =
    C\left(
        \frac{x-x_{\mathrm{peak}}}{H}
    \right)^{-a},
    \label{eq:decay_exponent}
\end{equation}
where $x_{\mathrm{peak}}$ is the peak
location of each profile, $C$ is the
amplitude, and $a$ is the decay exponent.
The fitting interval is
$x_{\mathrm{peak}}<x\leq4.5H$.
This interval largely overlaps the
non-equilibrium region reported by
Yin \textit{et al.} \cite{Yin2025}.
We determine $C$ and $a$ by minimizing
the streamwise integral of the squared
logarithmic discrepancy.
Piecewise-linear interpolation is used
for each profile.
The decay exponents range from
$0.030$ to $0.045$ for the Eq model
and from $0.143$ to $0.214$ for
the NE model.
The corresponding exponent for the
LBM reference is $0.198$.
The NE model yields larger decay
exponents than the Eq model at all
four grid resolutions.
These exponents are also closer to
the LBM value.
More rapid energy decay has been observed
in non-equilibrium regions of grid-generated
turbulence than in regions exhibiting
classical dissipation scaling
\cite{ValenteVassilicos2011,HearstLavoie2016}.
The present results are qualitatively
consistent with these observations.

We normalize each turbulence intensity
profile by its peak value:
$I^*=\langle I\rangle_A/
\langle I\rangle_{A,\mathrm{peak}}$.
The relative error with respect to the
LBM reference is evaluated over
$0.3\leq x/H\leq7.5$.
This interval extends from the LBM peak
to the downstream end of the plotted data.
The relative error is defined as
\begin{equation}
    E_M^{(r)}
    =
    \left[
    \frac{
        \displaystyle\int_{0.3}^{7.5}
        \left[
            I_M^{*(r)}(\xi)
            -I_{\mathrm{LBM}}^*(\xi)
        \right]^2
        \mathrm{d}\xi
    }{
        \displaystyle\int_{0.3}^{7.5}
        \left[I_{\mathrm{LBM}}^*(\xi)\right]^2
        \mathrm{d}\xi
    }
    \right]^{1/2},
    \label{eq:normalized_profile_error}
\end{equation}
where $\xi=x/H$, $r$ denotes the grid
resolution, and $M$ denotes the Eq or NE
model.
The integrals are evaluated exactly
for piecewise-linear interpolants of
the plotted data.
Table~\ref{tab:normalized_profile_error}
summarizes the normalized-profile errors
and their ratios.
The error ratio
$E_{\mathrm{NE}}^{(r)}/E_{\mathrm{Eq}}^{(r)}$
ranges from $0.180$ to $0.390$.
The NE model therefore reduces the
normalized-profile error by approximately
$61$--$82\%$ across the four grid resolutions.

The NE model exhibits the largest
normalized-profile error at $H/\Delta=2$.
We quantify the spatial spreading of PAD
as the fraction of the total streamwise
projected area allocated outside the
bounding box of the original tree.
We assume uniform $\mathrm{PAD}_x$
within each porous cell.
This fraction is $17.98\%$ at $H/\Delta=2$,
compared with $1.41$--$4.54\%$ at the
other grid resolutions.
The spatial spreading of PAD changes
the locations at which drag and
wake-production source terms are applied.
The greater spatial spreading at
$H/\Delta=2$ may therefore partly explain
the larger normalized-profile error.

Overall, the non-equilibrium corrections
substantially improve the prediction of
the streamwise evolution of turbulence
intensity, particularly its post-peak decay.
This improvement is achieved at all four
grid resolutions without adjusting the
coefficients in these corrections.

\begin{table}[htb]
    \centering
    \caption{
    Relative errors of the peak-normalized,
    plane-averaged turbulence intensity
    profiles and their ratios at four grid
    resolutions.
    The quantities $E_{\mathrm{Eq}}^{(r)}$
    and $E_{\mathrm{NE}}^{(r)}$ denote the
    relative errors of the Eq and NE models
    with respect to the LBM reference,
    respectively, at grid resolution $r$.
    The errors are evaluated using
    Eq.~\eqref{eq:normalized_profile_error}
    over $0.3\leq x/H\leq7.5$.
    Error ratios are calculated using
    unrounded values.
    }
    \label{tab:normalized_profile_error}
    \renewcommand{\arraystretch}{1.2}
    \setlength{\tabcolsep}{9pt}
    \begin{tabular}{cccc}
        \hline\hline
        $H/\Delta$
        & $E_{\mathrm{Eq}}^{(r)}$
        & $E_{\mathrm{NE}}^{(r)}$
        & $E_{\mathrm{NE}}^{(r)}/E_{\mathrm{Eq}}^{(r)}$ \\
        \hline
        1 & 0.632 & 0.154 & 0.243 \\
        2 & 0.682 & 0.266 & 0.390 \\
        4 & 0.704 & 0.135 & 0.192 \\
        8 & 0.699 & 0.126 & 0.180 \\
        \hline\hline
    \end{tabular}
\end{table}

\subsection{Dissipation rate and dissipation-to-TKE ratio}
\label{sec:results_dissipation}

\begin{figure}[htb]
    \centering
    \includegraphics[width=\linewidth]
    {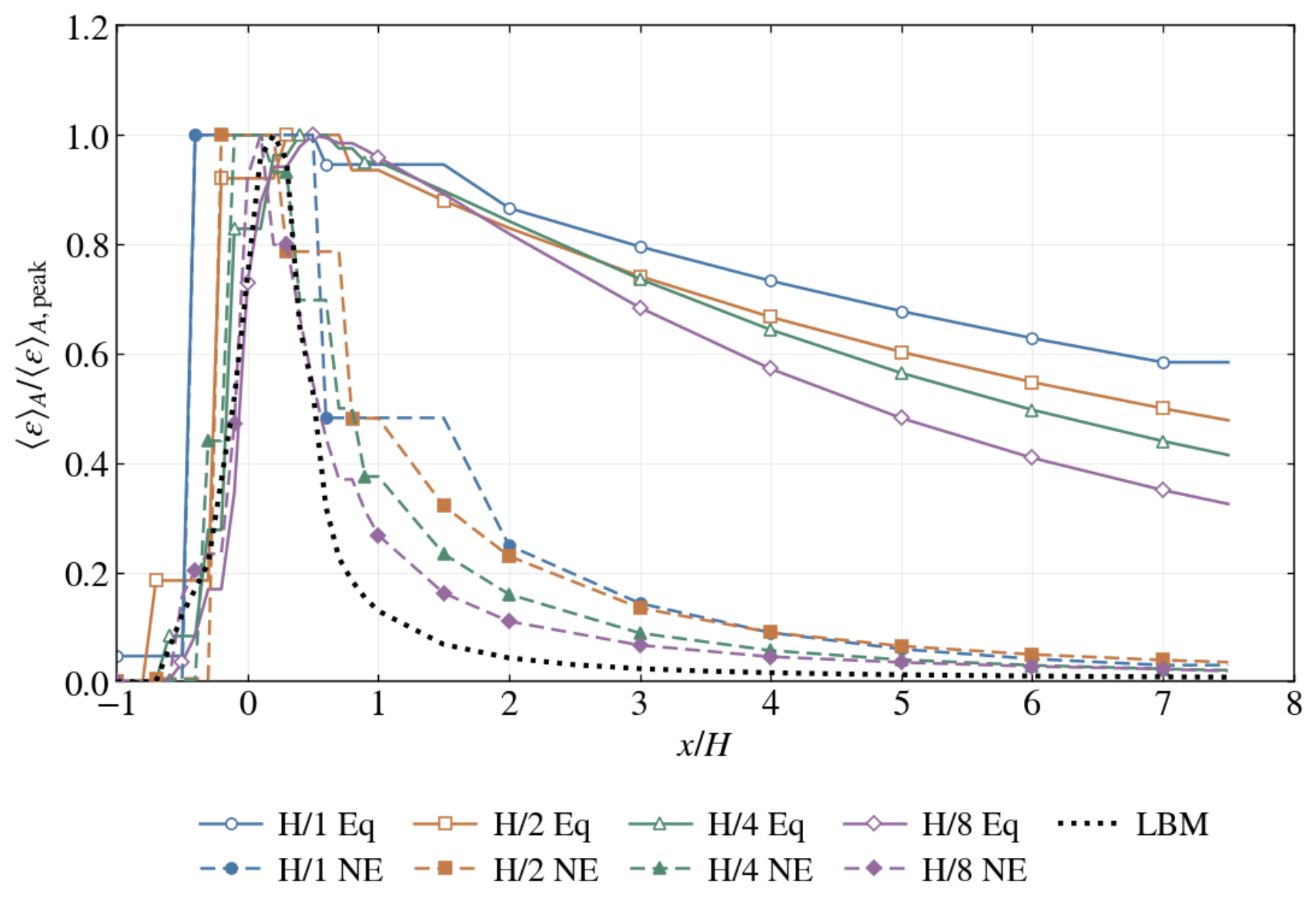}
    \caption{
    Streamwise distributions of the
    peak-normalized dissipation rate
    $\langle\varepsilon\rangle_A/
    \langle\varepsilon\rangle_{A,\mathrm{peak}}$
    for the Eq and NE models at four
    grid resolutions ($\Delta=H/1,H/2,H/4,H/8$),
    compared with the LBM reference
    at $Re_H=120{,}000$.
    Solid lines with open symbols represent
    the Eq model, and dashed lines with
    filled symbols represent the NE model.
    Different symbol shapes indicate
    different grid resolutions.
    The black dotted line represents
    the LBM reference.
    The averaging region $A$ is the smallest
    rectangle in the $y$--$z$ plane enclosing
    the streamwise projection of the original
    tree geometry.
    }
    \label{fig:normalized_epsilon}
\end{figure}

Figure~\ref{fig:normalized_epsilon}
compares the streamwise distributions of
the peak-normalized dissipation rate
$\langle\varepsilon\rangle_A/
\langle\varepsilon\rangle_{A,\mathrm{peak}}$.
Each profile is normalized by its own
peak value to compare the downstream decay.
The Eq model predicts much slower
post-peak decay than the LBM reference.
The NE model better reproduces the
downstream decay at all four grid resolutions.
It still overestimates the normalized
dissipation rate in the downstream wake.
Table~\ref{tab:peak_dissipation}
summarizes the peak dissipation rates
before normalization.
The Eq model underestimates the peak
dissipation rate by approximately one
to two orders of magnitude.
The NE model predicts peak values
of the same order of magnitude as
the LBM reference at all four grid
resolutions.
These results demonstrate that the
non-equilibrium corrections improve
the prediction of the streamwise
evolution of the dissipation rate.

\begin{figure}[htb]
    \centering
    \includegraphics[width=\linewidth]
    {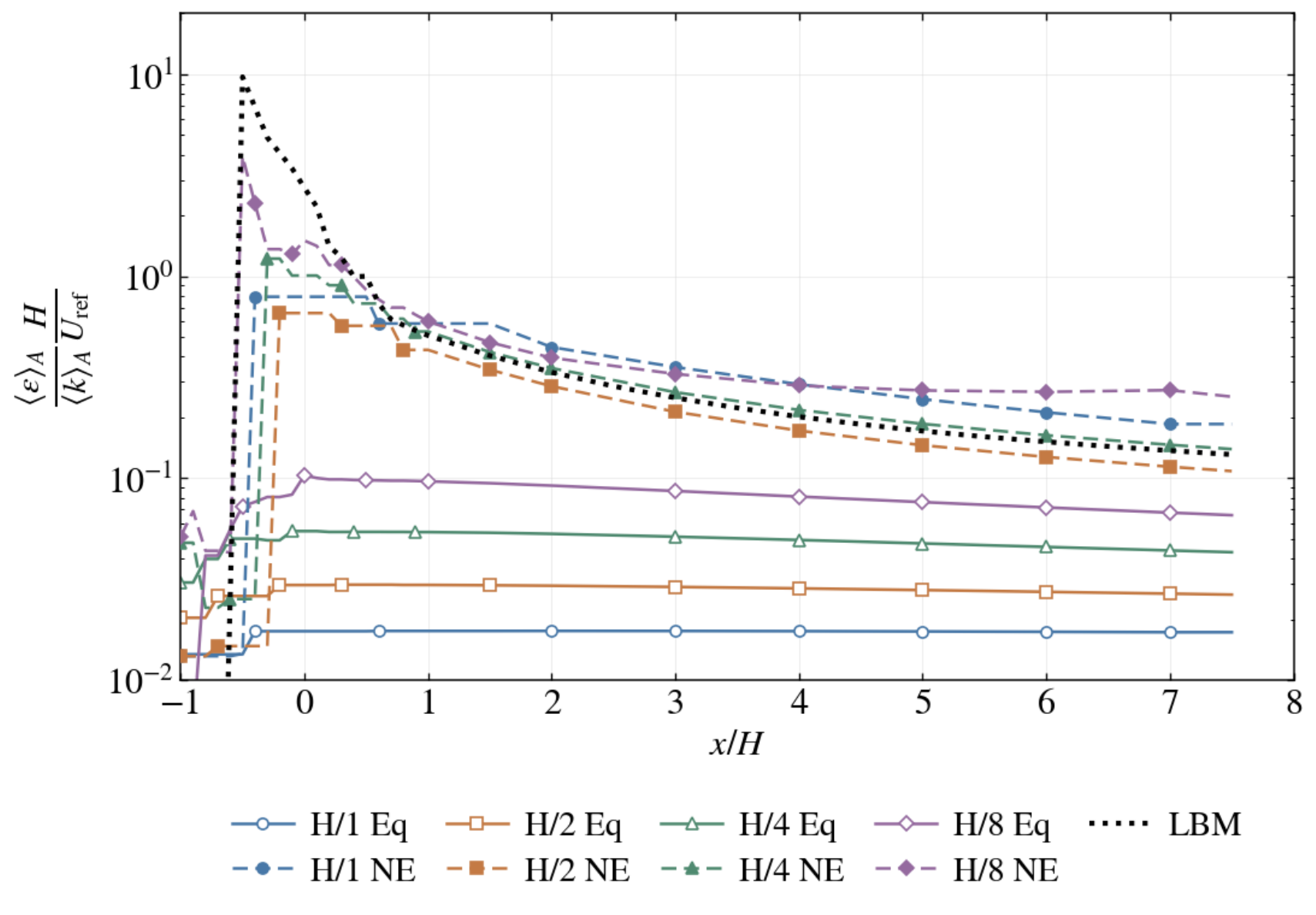}
    \caption{
    Streamwise distributions of the
    dimensionless dissipation-to-TKE ratio
    $(\langle\varepsilon\rangle_A/
    \langle k\rangle_A)H/U_{\mathrm{ref}}$
    for the Eq and NE models at four grid
    resolutions ($\Delta=H/1,H/2,H/4,H/8$),
    compared with the LBM reference
    at $Re_H=120{,}000$.
    Solid lines with open symbols represent
    the Eq model, and dashed lines with
    filled symbols represent the NE model.
    Different symbol shapes indicate
    different grid resolutions.
    The black dotted line represents
    the LBM reference.
    The averaging region $A$ is the smallest
    rectangle in the $y$--$z$ plane enclosing
    the streamwise projection of the original
    tree geometry.
    }
    \label{fig:normalized_epsoverk}
\end{figure}

Figure~\ref{fig:normalized_epsoverk}
compares the streamwise distributions of
the dimensionless dissipation-to-TKE ratio
$(\langle\varepsilon\rangle_A/
\langle k\rangle_A)H/U_{\mathrm{ref}}$.
The ratio $\varepsilon/k$ represents
the conventional inverse turbulence
time scale.
The LBM reference exhibits a peak near
the tree followed by a gradual
downstream decrease.
The Eq model substantially underestimates
the ratio and predicts little streamwise
variation in the downstream wake.
The NE model better reproduces
both the peak magnitude and the downstream
decrease at all four grid resolutions.

The total production terms for $k$ and
$\varepsilon$ are $P_k+S_k$ and
$C_{\varepsilon1}qP_k+S_\varepsilon$,
respectively.
The tree-induced source terms $S_k$ and
$S_\varepsilon$ each account for about
90\% or more of the corresponding total
production integrated over the porous cells.
This holds for both models at all four
grid resolutions.
Tree-induced production therefore dominates
shear production within the porous cells.
The contribution of the tree-induced
source terms to the Lagrangian derivative
of $\varepsilon/k$ is given by
\begin{equation}
    \left.
    \frac{D}{Dt}
    \left(\frac{\varepsilon}{k}\right)
    \right|_{\mathrm{tree}}
    =
    \frac{S_\varepsilon}{k}
    -
    \frac{\varepsilon}{k^2}S_k.
    \label{eq:tree_ratio_evolution}
\end{equation}
For the Eq model with $C_{\varepsilon4}=1$,
the two terms on the right-hand side
cancel each other.
The tree-induced source terms therefore
do not directly alter $\varepsilon/k$.
For the NE model, substituting
$S_\varepsilon=C_{\varepsilon4}q^{\mathrm{NE}}S_k$
into Eq.~\eqref{eq:tree_ratio_evolution}
with $C_{\varepsilon4}=1$ gives
\begin{equation}
    \left.
    \frac{D}{Dt}
    \left(\frac{\varepsilon}{k}\right)
    \right|_{\mathrm{tree}}^{\mathrm{NE}}
    =
    \left[f(\Lambda_{\mathrm{s}})-1\right]
    \frac{\varepsilon}{k^2}S_k.
    \label{eq:ne_tree_ratio_evolution}
\end{equation}
The non-equilibrium correction allows
the tree-induced source terms to alter
$\varepsilon/k$ according to the Lagrangian
derivatives of $k$ and $\varepsilon$.
The volume integral of this contribution
over the porous cells is positive at all
four grid resolutions.
This net positive contribution is consistent
with the improved prediction of the peak
dissipation-to-TKE ratio.

In conventional porous-media tree models,
the magnitude of $S_\varepsilon$ relative
to $S_k$ can be adjusted empirically
through $C_{\varepsilon4}$
\cite{Katul2004,VianaParenteLopes2021}.
The NE model instead modifies this
relationship through the non-equilibrium
correction to the inverse turbulence
time scale.
The NE model improves the prediction
of the dissipation-to-TKE ratio.
It retains $C_{\varepsilon4}=1$ and uses
the same formulation and coefficients
of $S_k$ as the Eq model.
The proposed non-equilibrium closure may
therefore reduce the reliance on empirical
adjustment of $C_{\varepsilon4}$.

\begin{table}[htb]
    \centering
    \caption{
    Peak values of the plane-averaged
    dissipation rate
    $\langle\varepsilon\rangle_{A,\mathrm{peak}}$
    ($10^{-2}\,\mathrm{m^2/s^3}$)
    at $Re_H=120{,}000$.
    }
    \label{tab:peak_dissipation}
    \renewcommand{\arraystretch}{1.2}
    \setlength{\tabcolsep}{9pt}
    \begin{tabular}{ccc}
        \hline\hline
        $H/\Delta$ & Eq & NE \\
        \hline
        1 & 0.0803 & 2.17 \\
        2 & 0.133  & 2.07 \\
        4 & 0.292  & 3.16 \\
        8 & 0.624  & 4.63 \\
        \hline
        \multicolumn{3}{c}{LBM reference: 9.19} \\
        \hline\hline
    \end{tabular}
\end{table}

\subsection{Length-scale relationship in non-equilibrium turbulence}
\label{sec:results_length_scale}

Previous LBM simulations of fractal tree wakes
\cite{Yin2025} showed that the ratio of the
longitudinal integral length scale $L_u$ to
the Taylor microscale $\lambda$ remains
approximately constant in the non-equilibrium
region.
The integral length scale $L_u$ cannot be
directly evaluated from the RANS results.
We instead examine the ratio of the modeled
energy-containing length scale $L$ to $\lambda$.

The length scale $L$ is evaluated using
Eqs.~\eqref{eq:equilibrium_length_scale}
and \eqref{eq:ne_length_scale} for the
Eq and NE models, respectively.
The Taylor microscale is estimated from
$k$ and $\varepsilon$ under the assumption
of local isotropy \cite{Taylor1935}:
\begin{equation}
    \lambda
    =
    \left(\frac{10\nu k}{\varepsilon}\right)^{1/2}.
    \label{eq:taylor_microscale}
\end{equation}
This assumption is supported by previous
LBM simulations of fractal tree wakes
\cite{Yin2025}, which showed that the
post-peak wake is nearly locally isotropic
at $Re_H=120{,}000$.

\begin{figure}[htb]
    \centering
    \includegraphics[width=\linewidth]
    {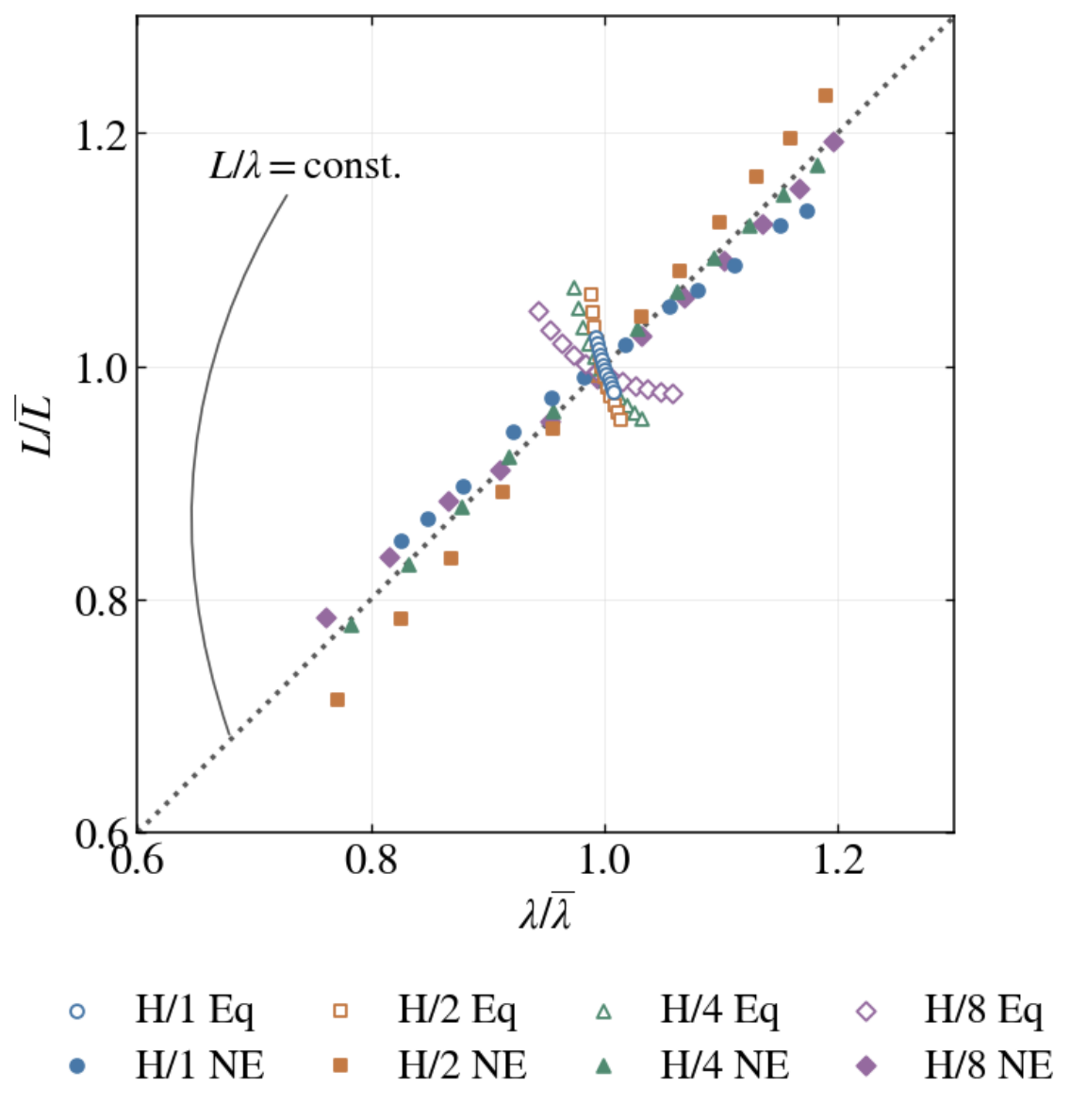}
    \caption{
    Relationship between the normalized
    energy-containing length scale
    $L/\overline{L}$ and Taylor microscale
    $\lambda/\overline{\lambda}$
    for the Eq and NE models at four grid
    resolutions ($\Delta=H/1,H/2,H/4,H/8$)
    at $Re_H=120{,}000$.
    Both length scales are evaluated along
    the wake centerline ($y=0$, $z=0.5H$)
    over $1.5\leq x/H\leq5.0$.
    The overbars denote the mean values
    over this interval.
    Open and filled symbols represent
    the Eq and NE models, respectively.
    Different symbol shapes indicate
    different grid resolutions.
    The dotted diagonal line represents
    $L/\lambda=\mathrm{const.}$
    }
    \label{fig:Loverlambda}
\end{figure}

Figure~\ref{fig:Loverlambda}
compares the normalized length scales
$L/\overline{L}$ and
$\lambda/\overline{\lambda}$
for the Eq and NE models.
Both length scales are evaluated along
the wake centerline ($y=0$, $z=0.5H$)
over $1.5\leq x/H\leq5.0$.
The overbars denote the mean values
over this interval.
This interval was selected with reference
to the non-equilibrium wake region reported
by Yin \textit{et al.} \cite{Yin2025}.
It excludes the immediate vicinity
of the porous cells.
The diagonal line represents
$L/\overline{L}=\lambda/\overline{\lambda}$,
which corresponds to
$L/\lambda=\mathrm{const.}$

The Eq model exhibits a negative
relationship between the two normalized
length scales at all four grid resolutions.
The results of the NE model
are distributed close to the diagonal line.
Table~\ref{tab:length_scale_slopes}
summarizes the slopes of linear fits of
$L/\overline{L}$ against
$\lambda/\overline{\lambda}$.
The slopes range from $-4.00$ to $-0.57$
for the Eq model and from $0.82$ to $1.24$
for the NE model.
The NE model thus predicts an approximately
proportional relationship between $L$
and $\lambda$ at all four grid resolutions.

The NE model also exhibits larger
relative variations in both length
scales than the Eq model.
For the LBM reference, the normalized
length scales along the wake centerline
over the same interval range from
$0.86$ to $1.13$ for
$\lambda/\overline{\lambda}$ and from
$0.79$ to $1.37$ for
$L_u/\overline{L_u}$.
The NE model predicts relative variations
comparable to those of the LBM reference.
The Eq model predicts smaller relative
variations.
Equation~\eqref{eq:taylor_microscale}
shows that $\lambda$ is proportional to
$(\varepsilon/k)^{-1/2}$.
The equilibrium-based length scale
$L^{\mathrm{Eq}}$ is proportional to
$k^{1/2}(\varepsilon/k)^{-1}$.
The weak streamwise variation in
$\varepsilon/k$ is consistent with
the limited variation in $\lambda$
predicted by the Eq model.
The slow decay of turbulence intensity
and the weak variation in $\varepsilon/k$
are also consistent with the limited
variation in $L^{\mathrm{Eq}}$.

From Eqs.~\eqref{eq:equilibrium_length_scale},
\eqref{eq:ne_length_scale}, and
\eqref{eq:taylor_microscale},
we obtain
$L^{\mathrm{Eq}}/\lambda
\propto k/\sqrt{\varepsilon}$
and
$L^{\mathrm{NE}}/\lambda
\propto k/[\sqrt{\varepsilon}f(\Lambda_{\mathrm{s}})]$.
Two effects can alter the length-scale
relationship in the NE model.
The first is the change in the predicted
distributions of $k$ and $\varepsilon$.
The second is the direct correction to
$L$ through $1/f(\Lambda_{\mathrm{s}})$.
We evaluate
$L^{\mathrm{Eq}}$ using $k$ and $\varepsilon$
predicted by the NE model.
The resulting slopes range from $0.65$
to $1.16$ and remain positive at all
four grid resolutions.
The changes in the slopes caused by
the direct correction to $L$ are small
compared with the differences between
the Eq and NE models.
This suggests that the difference in
the length-scale relationship arises
primarily from changes in the predicted
distributions of $k$ and $\varepsilon$.
As shown in the preceding subsections,
the non-equilibrium corrections improve
the agreement with the LBM reference
in turbulence intensity, dissipation rate,
and dissipation-to-TKE ratio.
The improved length-scale relationship
can be interpreted as a further
manifestation of the improved prediction
of the turbulent field.

\begin{table}[htb]
    \centering
    \caption{
    Slopes of linear fits of
    $L/\overline{L}$ against
    $\lambda/\overline{\lambda}$
    for the Eq and NE models at four
    grid resolutions over
    $1.5\leq x/H\leq5.0$.
    }
    \label{tab:length_scale_slopes}
    \renewcommand{\arraystretch}{1.2}
    \setlength{\tabcolsep}{9pt}
    \begin{tabular}{ccc}
        \hline\hline
        $H/\Delta$ & Eq & NE \\
        \hline
        1 & -3.151 & 0.815 \\
        2 & -4.000 & 1.243 \\
        4 & -1.820 & 0.987 \\
        8 & -0.570 & 0.915 \\
        \hline\hline
    \end{tabular}
\end{table}

\section{Conclusions}
\label{sec:conclusions}

In this study, we developed a non-equilibrium
extension of the standard $k$--$\varepsilon$
model for porous-media representations
of fractal trees.
Based on TSDIA, we introduced corrections
involving Lagrangian derivatives of $k$
and $\varepsilon$ into the closure relations
for the eddy viscosity and inverse
turbulence time scale.
We compared the Eq and NE RANS models
with the LBM reference for a fractal tree
with $n=8$ at $Re_H=120{,}000$ using four
grid resolutions ($H/\Delta=1,2,4,8$).

The NE model substantially improved
the prediction of the streamwise evolution
of turbulence intensity, particularly
its post-peak decay.
The NE model also improved the prediction
of both the peak magnitude and downstream
decay of the dissipation rate.
The magnitude and streamwise variation
of the dissipation-to-TKE ratio were
better reproduced.
These improvements were achieved at all
four grid resolutions without adjusting
the coefficients in the non-equilibrium
corrections.
The NE model further predicted an
approximately proportional relationship
between the modeled energy-containing
length scale and the Taylor microscale
at all four grid resolutions.
This relationship is in qualitative
agreement with the LBM findings.
The proposed model reproduces key
characteristics of non-equilibrium
turbulence in fractal tree wakes without
resolving the detailed branching geometry.
This capability could improve urban
micrometeorological simulations.

The present validation is limited to
a single tree geometry, Reynolds number,
and inflow condition.
Further validation is required over
a wider range of these conditions.
Interactions between tree wakes can affect
non-equilibrium dissipation
\cite{YinPaired2025}.
The model should also be evaluated
for multiple trees.
The proposed non-equilibrium closure
could also be extended to large-eddy
simulation (LES).
The TSDIA-based subgrid-scale (SGS) kinetic
energy model of Yoshizawa and Horiuti
\cite{YoshizawaHoriuti1985} provides
a theoretical basis for this extension.

\begin{acknowledgments}
The authors would like to thank Dr. Nobumitsu Yokoi for fruitful discussions and valuable advice on turbulence closure theory and non-equilibrium turbulence. This work was partly supported by the MEXT Next-Generation Computational Science Global Reach \& Innovation Program, "Development and Social Implementation of a Next-Generation Computational Science Platform Driven by Fluid Science" (Grant No. JPMXP1920260401). The computations were performed on the TSUBAME4.0 supercomputer provided by Institute of Science Tokyo.
\end{acknowledgments}

\section*{AUTHOR DECLARATIONS}

\subsection*{Conflict of Interest}

The authors have no conflicts to disclose.

\section*{Data Availability Statement}
The data that support the findings of this study are available from
the corresponding author upon reasonable request.

\appendix
\section{Sensitivity to the wake-production coefficient $\beta_p$}
\label{app:betap}

\begin{figure}[htb]
    \centering
    \includegraphics[width=\linewidth]
    {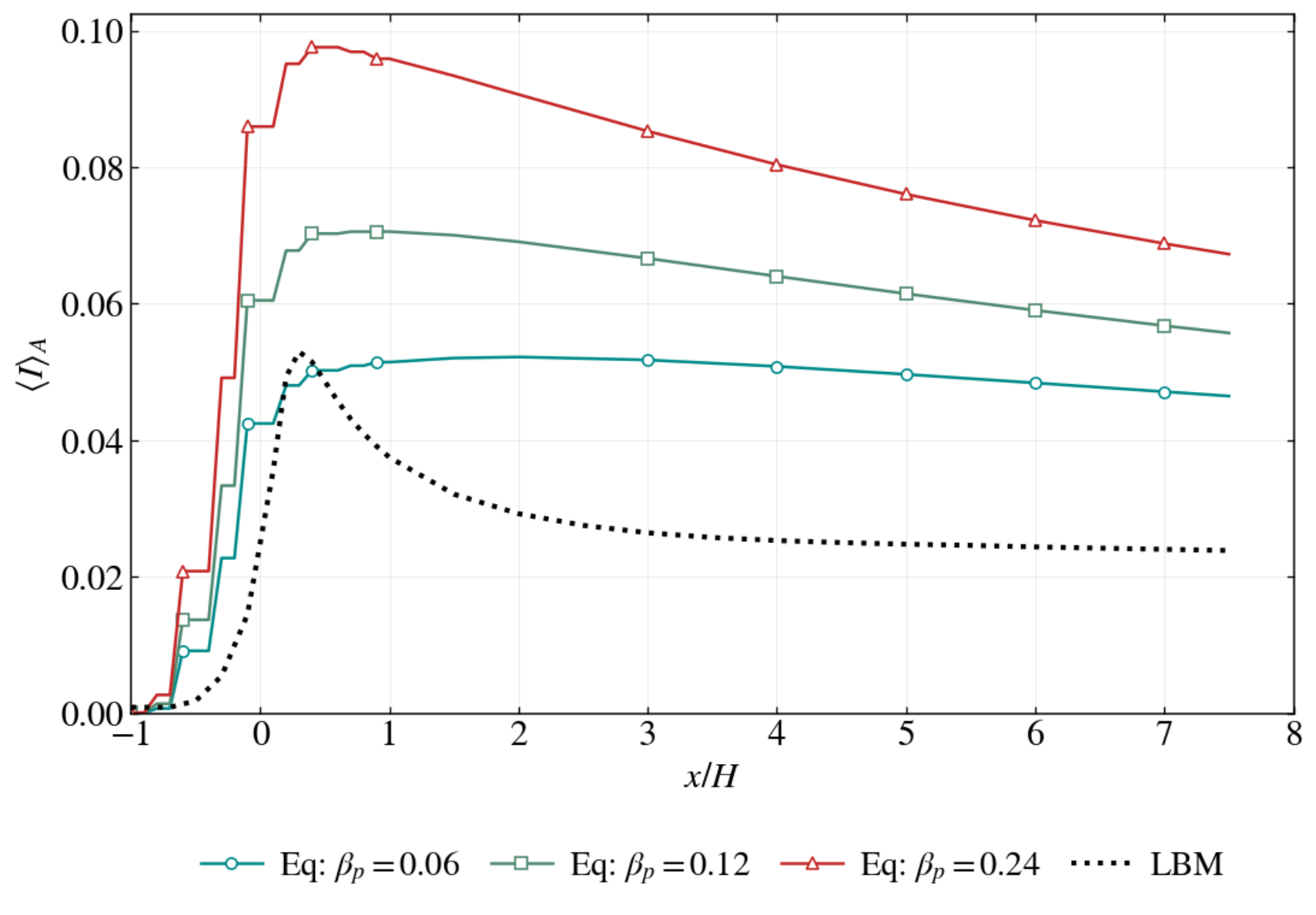}
    \caption{
    Streamwise distributions of plane-averaged
    turbulence intensity $\langle I\rangle_A$
    for the Eq model with three wake-production
    coefficients ($\beta_p=0.06,0.12,0.24$)
    at $\Delta=H/4$, compared with the LBM
    reference at $Re_H=120{,}000$.
    Solid lines with open symbols represent
    the Eq model.
    Different symbol shapes indicate
    different values of $\beta_p$.
    The black dotted line represents
    the LBM reference.
    }
    \label{fig:betap_sensitivity}
\end{figure}

We perform a sensitivity analysis of
$\beta_p$ using the Eq model at $H/\Delta=4$.
Three values of $\beta_p$ are considered:
$0.06$, $0.12$, and $0.24$.
Figure~\ref{fig:betap_sensitivity}
compares the streamwise distributions of
plane-averaged turbulence intensity
$\langle I\rangle_A$ with the LBM reference.

For $\beta_p=0.06$, the peak turbulence
intensity is close to that of the LBM
reference.
The peak is located farther downstream.
The turbulence intensity also decays
much more slowly than in the LBM reference.
Increasing $\beta_p$ leads to a greater
post-peak decrease in turbulence intensity.
Both the peak and downstream turbulence
intensities are further overestimated.
Adjusting $\beta_p$ alone does not adequately
reproduce the turbulence intensity
distribution in the Eq model,
even when the peak value is closely matched.

\bibliography{aipsamp}

\end{document}